\documentclass[%
 amsmath,amssymb,
 aps,
prd,showpacs,onecolumn,superscriptaddress
]{revtex4-2} 

\usepackage{graphicx} 
\usepackage{dcolumn} 

\usepackage{amsmath} 
\usepackage{amssymb} 
\usepackage{bm}
\usepackage{booktabs}
\usepackage{color}

\usepackage[normalem]{ulem} 
\usepackage[dvipsnames]{xcolor} 
\usepackage{hyperref} 
\usepackage{bm} 
\usepackage{amsthm,amsmath,amssymb} 
\usepackage{mathrsfs} 
\usepackage{url}
\usepackage{newunicodechar}
\newunicodechar{，}{,}

\begin{document}

\preprint{APS/123-QED}

\title{Fermionic Love numbers of Kerr-Newman black holes}

\author{Rundong Tang}
\affiliation{School of Physics and Optoelectronics, South China University of Technology, Guangzhou 510641, China}

\author{Xiangdong Zhang} %
\email{scxdzhang@scut.edu.cn} 
\affiliation{School of Physics and Optoelectronics, South China University of Technology, Guangzhou 510641, China}


\date{\today} 

\begin{abstract}
Tidal Love numbers characterize the static linear response of a gravitational object to an external tidal perturbation, offering a direct and physically meaningful probe of near-horizon and asymptotic spacetime geometry. In this work, we investigate the fermionic tidal Love numbers for charged spinning black holes in general relativity, specifically Kerr-Newman black holes, by systematically solving the static massless Dirac equation under the requirement of full regularity at the future event horizon. Through rigorous asymptotic matching of the far-region solution, we demonstrate that for generic charged spinning black holes, the fermionic tidal Love numbers do not vanish in the extremal limit, a behavior qualitatively distinct from the non-spinning charged case, where existing results indicate the corresponding Love numbers vanish identically as extremality is approached. Furthermore, within the parameter regime we examined, the fermionic tidal Love numbers are found to be purely real, which stands in sharp contrast to the previously reported bosonic sector results, where the corresponding tidal Love numbers take purely imaginary values. Our analysis highlights that the exact cancellation of Love numbers observed in spherically symmetric extremal black hole backgrounds no longer holds generically for axisymmetric extremal black holes with both spin and charge.
\end{abstract}
\maketitle

\section{INTRODUCTION}
When a self-gravitating body is placed in an external tidal field, it develops induced multipole moments, and the ratios of these moments to the applied field define the body's tidal Love numbers \cite{Love:1909yed}. Tidal Love numbers (TLNs) therefore characterize the static linear response of a field to an external tidal perturbation and provide a probe of black hole geometry \cite{Binnington:2009bb,Damour:2009vw,rodriguez2026love,Chakraborty:2026qru,liu2025quasinormalmodestidallove}. TLNs are important probes in gravitational-wave astronomy: they affect the phase evolution of binary inspiral signals and offer a route to detecting the internal structure of compact objects, which present-day detectors can probe with ever-increasing precision \cite{Hinderer2008,Flanagan2008,Damour2012,Yagi2013,Yagi2016,gw170817,Veitch2015,GEORGE2018,shenping2026}. Explicit calculations of bosonic responses in general relativity have shown that several families of asymptotically flat black holes in four-dimensional spacetime have exactly vanishing TLNs \cite{Damour:2009vw,Binnington:2009bb,Chia:2020yla,Gurlebeck:2015xpa,Poisson:2014gka,Landry:2015zfa,Pani:2015hfa,LeTiec:2020bos}. These results align with the no-hair theorem and underscore the unique nature of black holes among astrophysical compact objects \cite{Hui_2022,PhysRevD.5.2403}. The geometric origin of this vanishing is understood as a consequence of a hidden ladder symmetry \cite{Hui:2021vcv,Hui:2022vbh,Charalambous:2021kcz,Zhouprl,Berens_2023}.

In Ref.~\cite{paniKerr}, the authors extended the calculations to fermionic fields by defining fermionic TLNs analogous to their bosonic counterparts, and showed that the fermionic TLNs are generally nonvanishing. Then the fermionic TLNs attract more attention \cite{DuYongbin2026}. Subsequently, the authors of Refs.~\cite{PANG2026140555,pang2026extremal} investigated the static fermionic response in spherical charged black hole backgrounds. They found that the resulting static fermionic TLNs are nonvanishing for both the classical Reissner--Nordstr\"om (RN) black holes and black holes in theories beyond general relativity (GR), except in the extremal non-spinning charged case. A geometric explanation for the nonvanishing fermionic TLNs---and for their vanishing in the spherical extremal case, even in theories beyond GR---has not yet been found. To gain further insight into this behavior of fermionic fields, it is natural to extend the calculations to axisymmetric black hole backgrounds.

In GR and astronomy, the asymptotically flat spacetime of a spinning, charged black hole is described by the Kerr--Newman (KN) solution \cite{kerrnewmanmetricreview,kerrnewmanfirst,kerr1,kerr2,kerr3,kerr4,kerr5,kerr6}. The KN solution is regarded as sufficiently general for an astrophysical black hole, since the Kerr and Reissner--Nordstr\"om solutions are recovered as special cases of its parameter space. For the spinning uncharged black holes, namely the Kerr black holes, the purely imaginary values of the bosonic TLNs and the nonvanishing fermionic TLNs \cite{paniKerr,LeTiec:2020bos} indicate a qualitative structural difference from spherical spacetimes. A natural extension is to consider the extremal KN case. From the effective field theory perspective \cite{Goldberger2006,Porto2016,Cardoso2018}, TLNs correspond to response coefficients in a worldline description \cite{Kol:2012,Hui:2021vcv}, and fermionic probes may introduce new operator structures. It is therefore worthwhile to investigate whether the vanishing of the fermionic TLNs persists for axisymmetric charged black holes with degenerate horizons.

Bosonic perturbations in the KN background are markedly less tractable: the electromagnetic and gravitational sectors are coupled, and the resulting equations resist separation into decoupled Teukolsky form for the two sectors
\cite{Dudley1979,knseparation1,Ferrari1984,Dias:2022,Giorgi2022,panikn}. Fermionic
Love numbers, by contrast, enjoy a decisive analytic advantage. For massless neutrino
fields the Teukolsky equation decouples with far greater ease---a simplification rooted in two structural features of the problem: the spinor space splits into two independent chiral subspaces, and the fields may be treated in the test-field limit.
Together these render the problem fully tractable in closed form and allow us to carry the analysis through to completion, yielding results that are both complete and elegant. This brings the fermionic sector of the problem to a definitive close.

This paper is structured as follows. In Sec.(\ref{section:black hole solution}) we briefly introduce
the KN black hole solutions and Dirac equations of massless neutrino fields in the Newman-Penrose formalism. In Sec.(\ref{section:separation}) we separate the Dirac equation into radial and angular parts, and then solve the radial equation. By defining the tidal Love numbers, we match the radial solutions to the boundary conditions at the outer event horizon and spatial infinity to extract the Love numbers in Sec.(\ref{section:Love number calculation}). Then in Sec.(\ref{section:conclusion}) we discuss the main results and potential directions for the future analysis. Throughout this paper we work with units $c=G=1$.

\section{BlACK HOlE SOlUTIONS AND DIRAC EQUATIONS}\label{section:black hole solution} 
\subsection{The Kerr-Newman solution}
The most general solution of a spinning black hole that carries electric charges in GR is described by the KN metric \cite{kerrnewmanmetricreview}::
\begin{align}
    ds^2 = -\frac{\Delta}{\Sigma} \left(dt - a \sin^2\theta \, d\phi\right)^2 + \frac{\Sigma}{\Delta} dr^2 + \Sigma d\theta^2 + \frac{\sin^2\theta}{\Sigma} \left[(r^2 + a^2)d\phi - a dt\right]^2,
\end{align}
where:
\begin{align}
    \Sigma = r^2 + a^2 \cos^2\theta,
\end{align}
and
\begin{align}
   \Delta = r^2 - 2Mr + a^2 + Q^2.
\end{align}
In the functions, the parameters are $M$ the black hole mass, $Q$ the electric charge and $J=aM$ the angular momentum, respectively. From now on we will also regard $a$ as the angular momentum. The most general solution means that we can reproduce the solution of Kerr black hole (uncharged spinning), RN black hole (charged non-spinning) and Schwarzschild black hole (uncharged non-spinning) by setting $a\to 0$ or $Q\to 0$. The event horizons can be obtained by solving the following equation:
\begin{align}
    \Delta = r^2 - 2Mr + a^2 + Q^2=0,
\end{align}
and the roots denote the position of the event horizons:
\begin{align}
    r_+ = M+\sqrt{M^2 - a^2 - Q^2}, \quad r_- = M-\sqrt{M^2 - a^2 - Q^2},
\end{align}
with plus denotes the outer horizon and minus denotes the inner horizon. The extremal KN black hole has a degenerate horizon, meaning that the two horizons are at the same position:
\begin{align}
    r_+ = r_-,
\end{align}
which gives the extremal condition:
\begin{align}
    a^2 + Q^2 = M^2.
\end{align}
Among the mentioned solutions, the RN and Kerr solution has two horizons that degenerate in the extremal case, only the Schwarzschild solution has one horizon.

Note that it is not the charge but the angular momentum results in a deformation from the spherical background to an axisymmetric background, enlarging the parameter space of RN black hole and results in different geometric structures for the charged black hole backgrounds.

\subsection{The Dirac equation}
In this paper we consider a massless spin-$\frac{1}{2}$ Dirac field, i.e., the neutrino field. The dynamics of a massless spin-$\frac{1}{2}$ Dirac spinor in curved spacetime can be decomposed into two independent subspaces, decribing the dynamics of left and right chiral Weyl spinor, respectively. Then the Dirac equation is decomposed as the Weyl equation \cite{Teukolsky1973}:
\begin{align}
    \nabla^{AA^{'}} \psi_A=0,
\end{align}
where $\psi_A$ is a Weyl spinor field and the capital latins denonte the spinor indices and $\nabla$ is the covariant derivative operator, in spinor-index notation. It is more convinient to solve the Weyl equation in the Newman-Penrose (NP) formalism, in which all the tensorial quantities are projected onto a set of orthonormal tetrads. As a normal procedure, we introduce the null tetrads as follows:
\begin{align}
    l^\mu &= \frac{1}{\Delta}[(r^2 + a^2), \Delta, 0, a],\\
    n^\mu &= \frac{1}{2\Sigma}[r^2 + a^2, -\Delta, 0, a],\\
    m^\mu &= \frac{1}{\sqrt{2}(r + ia \cos \theta)}[ia \sin \theta, 0, 1, \frac{i}{\sin \theta}],
\end{align}
together with $\bar{m}^\mu$, the complex conjugate of $m^\mu$. The tetrads satisfy the following relation:
\begin{align}
    -g_{\mu\nu} l^\mu n^\nu = g_{\mu\nu} m^\mu \bar{m}^\nu = 1,
\end{align}
and all other inner products, such as the squared norm of themselves, are zero.

Then we define the directional derivatives related to the four vectors:
\begin{align}
    D=l^\mu \nabla_\mu, \quad \mathbf{\Delta}=n^\mu \nabla_\mu, \quad \delta=m^\mu \nabla_\mu, \quad \bar \delta=\bar{m}^\mu \nabla_\mu.
\end{align}
Note that, since the NP quantities are all scalar fields, the four directional direvatives are just ordinary partial dirivatives (contracted with null tetrads). To go furthur, we need the nonvanishing spin coefficients in KN spacetime. The definition are listed in detail in Appendix.(\ref{appendix}), we only show them here \cite{Teukolsky1973}:
\begin{align}
    &\rho = -1/(r - ia \cos \theta) , \quad \beta = -\bar{\rho} \cot \theta/(2\sqrt{2}) , \quad \pi = ia\rho^2 \sin \theta/\sqrt{2} , \quad \tau = -ia\rho\bar{\rho} \sin \theta/\sqrt{2} , \nonumber\\
    &\mu = \rho^2\bar{\rho}\Delta/2 , \quad \gamma = \mu + \rho\bar{\rho}(r - M)/2 , \quad \alpha = \pi - \bar{\beta},
\end{align}
where the overbar denotes the complex conjugate of the quantities.

To solve the Weyl equations with NP formalism, we need to solve for the dyad components of the spinor:
\begin{align}
    \psi_{A}=\psi_{1} o_{A} + \psi_{2} \iota_{A},
\end{align}
where the dyads $o_A,\,\iota_A$ are defined to expand the vectors in spinor space. Then the Weyl equations can be translated to the equations for the components in the NP formalism:
\begin{align}\label{eq:eq for psi}
    (D - \rho + \varepsilon)\psi_2 - (\bar{\delta} - \alpha + \pi)\psi_1 &= 0,\\
    (\delta - \tau + \beta)\psi_1 - (\mathbf{\Delta} - \gamma + \mu)\psi_2 &= 0.
\end{align}
These equations are first order differential equations of the two spinor components. These equations can be further translated into a second order equations. Operate on the second line with $(D + \bar{\epsilon} - \rho - \bar{\rho})$ and on the first line with $(\delta - \bar{\alpha} - \tau + \bar{\pi})$ and subtract one equation from the other, we arrive at the following second order equation of one component, say $\psi_1$ \cite{Teukolsky1973}:
\begin{align}
    [(D + \bar{\epsilon} - \rho - \bar{\rho})(\mathbf{\Delta} - \gamma + \mu) - (\delta - \bar{\alpha} - \tau + \bar{\pi})(\bar{\delta} - \alpha + \pi)]\psi_1 = 0,
\end{align}
the equation of component $\psi_2$ can be derived by the exchanging $l^\mu \leftrightarrow n^\mu,\, m^\mu \leftrightarrow \bar{m}^\mu$ in the definitions of the directional derivatives and spin coefficients. However it is simpler to work with the first order equations and we will solve them in the next section.

\section{SEPARATION OF WEYl EQUATION AND SOlUTIONS}\label{section:separation}
A remarkable property of this solution is that any perturbation in KN spacetime can be decomposed
into one or more spin-s scalar wave functions that admit a separable form. The deconposition of the components can be done by use of the spin-weighted spheroidal harmonics $S_\pm (\theta)$, which generalize the spin-weighted spherical harmonics to the axisymmetric background. But now we regard angular functions $S_\pm (\theta)$ as arbitrary and write:
\begin{align}
    \psi_1 = e^{-i\omega t} e^{im\varphi} S_-(\theta) R_-(r).
\end{align}
\begin{align}
    \psi_2 = e^{-i\omega t} e^{im\varphi} S_+(\theta) \rho R_+(r).
\end{align}

Substituting the expressions of spin coefficients and the components of null tetrad, we can separate Eq.(\ref{eq:eq for psi}) into radial and angular parts. For the radial part, we have:
\begin{align}\label{eq:radial eq}
    \sqrt{2}\frac{dR_+}{dr} - \sqrt{2}\frac{i}{\Delta} [ \omega(r^2 + a^2) - ma  ]  R_+ &= \lambda R_- ,\\
    \frac{\sqrt{2}\Delta}{2} \frac{dR_-}{dr} + \frac{\sqrt{2}}{2}\left[i\omega(r^2 + a^2) - ima + r-M\right] R_- &= \lambda R_+ .
\end{align}
The radial equations then are easily deduced to the second order radial Teukolsky equations by taking a further derivative with respect to the radius $r$ on both sides of Eq.(\ref{eq:radial eq}). We show the equation for the function $R_-$ \cite{Teukolsky1973,LEE1977}:
\begin{align}\label{eq:radial teukolsky eq}
    \Delta^{-1/2} \frac{d}{dr} \left( \Delta^{3/2} \frac{dR}{dr} \right) + \left[ \frac{K^2 - i(r - M)K}{\Delta} + 2i\omega r - A_{lm} - (a\omega)^2 + 2am\omega \right] R = 0,
\end{align}
with $K=(r^2 + a^2)\omega - ma$. In this equation and the following context we simply denote $R_-$ as the radial function $R$ since the TLNs of component $\psi_2$ are derived with the same form up to a sign.

The angular equation for static perturbations reduces to the spin-weighted spherical harmonic equation for integer or half-integer values $|m| \leq l,\,l \geq |s|$. The spin-weighted spheroidal harmonics for the decomposition of $\psi_1$ has spin weight $1/2$ and satisfy the following equations:
\begin{align}
    \left( \frac{d}{d\theta} + \frac{\cos \theta}{2 \sin \theta} - a\omega \sin \theta + \frac{m}{\sin \theta} \right) S_+ &= -\lambda S_- ,\\
    \left( \frac{d}{d\theta} + \frac{\cos \theta}{2 \sin \theta} + a\omega \sin \theta - \frac{m}{\sin \theta} \right) S_- &= \lambda S_+ ,
\end{align}
which can also be deduced to a second order equation, as the eigenequation of the spin-weighted spheroidal harmonics:
\begin{align}\label{eq:eigenequation of spheroidal}
    \frac{1}{\sin \theta} \frac{d}{d\theta} \left( \sin \theta \frac{dS_-}{d\theta} \right) + \left( a^2\omega^2 \cos^2 \theta - \frac{m^2}{\sin^2 \theta} - a\omega \cos \theta - \frac{m \cos \theta}{\sin^2 \theta} - \frac{\cot^2 \theta}{4} + \frac{1}{2} + A_{lm} \right) S_- = 0,
\end{align}
where in Eq.(\ref{eq:radial teukolsky eq}) and Eq.(\ref{eq:eigenequation of spheroidal}) $A_{lm}$ are the eigenvalues of the eigenequation to be determined. Note that the eigenvalues depend in general on $a\omega$ and must be calculated numerically. However, there is an
approximate analytic expression in the small-$a\omega$ limit,
\begin{align}
    A_{l m} = l(l + 1) - \frac{3}{4} + \mathcal{O}(a^2\omega^2).
\end{align}

Black hole rotation enriches the tidal response with new features, and a thorough understanding of the corresponding Love numbers is essential to quantify how angular momentum modifies the deformability of the horizon and its induced multipole moments. Since the TLNs are analysed as the static linear responses of a test field, we need to solve Eq.(\ref{eq:radial teukolsky eq}) in the static limit, i.e., $\omega\to 0$:
\begin{align}
    \left[a^2 + Q^2 + r(-2M + r)\right] \frac{d^2 R}{dr^2}+ 3(r - M) \frac{d R}{dr} + \left[ \frac{3}{4} - l(1+l) + \frac{a m (a m - i(M - r))}{a^2 + Q^2 + r(-2M + r)} \right] R(r) =0.
\end{align}
The static limit has a simply form and thanks to the limit $\omega\to 0$ we can select $A_{lm}$ as $l(l + 1) - \frac{3}{4}$. The static radial Teukolsky equation has three regular singular points at $r_+ = M+\sqrt{M^2 - a^2 - Q^2}, \, r_- = M-\sqrt{M^2 - a^2 - Q^2}$ and $r\to +\infty$, respectively. By a redefinition of the variable:
\begin{align}
    z=\frac{r-r_+}{r_+-r_-},
\end{align}
the singularities are transformed to $z=0,\,-1,\,+\infty$ and we can transform the equation to the hypergeometric equation. Before transforming, we need to impose the regular condition since a physical fields must be regular at the outer horizon. Near the horizons the solution behaves as a power law
\begin{align}
    R(r)\overset{r\to r_+}{\sim}(r-r_+)^\alpha,
\end{align}
and
\begin{align}
    R(r)\overset{r\to r_-}{\sim}(r-r_-)^\beta,
\end{align}
the regularity requires that the indices must be
\begin{align}
    \alpha=-\frac{1}{2}+\frac{ima}{r_+-r_-}, \quad \beta=-\frac{1}{2}-\frac{ima}{r_+-r_-},
\end{align}
which means the solution behaves as an ingoing wave at the horizons.

Defining a new function that relates to the radial function $R(r)$ in the following way:
\begin{align}
    R(z)=z^\alpha (z+1)^\beta w(z),
\end{align}
substituting into the radial equation and transforming to the variable $z$ results to the hypergeometric function of $z$:
\begin{align}
    z(1 + z) \frac{d^2w}{dz^2} + \left( \frac{1}{2} + \frac{i a m}{\sqrt{-a^2 + M^2 - Q^2}} + z \right) \frac{dw}{dz} -\frac{1}{4}(1 + 2l)^2 w =0.
\end{align}
It can be seen that the most general solution of the function is a linear combination of hypergeometric functions:
\begin{align}
    w(z) =C_{1}\mathbf{F}(\mathbf{a},\mathbf{b};\mathbf{c};-z) + z^{\frac{1}{2}-\frac{2i a m}{r_+ - r_-}}C_{2}\mathbf{F}(\mathbf{a}-\mathbf{c}+1,\mathbf{b}-\mathbf{c}+1;2-\mathbf{c};-z),
\end{align}
where we use $\mathbf{F}(\mathbf{a},\mathbf{b};\mathbf{c};x)$ to denote the hypergeometric functions $_2 F_1(\mathbf{a},\mathbf{b};\mathbf{c};x)$ with parameters
\begin{align}
    \mathbf{a} &=-\frac{1}{2}-l,\\
    \mathbf{b} &=\frac{1}{2}+l,\\
    \mathbf{c} &=\frac{1}{2}+\frac{i a m}{\sqrt{-a^2+M^2-Q^2}}，
\end{align}
where $r_+-r_-=2\sqrt{-a^2+M^2-Q^2}$. Then the total solution to the radial Teukolsky equation with respect to $z$ has an analytic form:
\begin{align}
    R(z)&=z^{-\frac{1}{2} + \frac{iam}{r_+-r_-}} (1 + z)^{-\frac{1}{2} - \frac{iam}{r_+-r_-}} C_{1}\mathbf{F}(\mathbf{a},\mathbf{b};\mathbf{c};-z) \nonumber\\
    &+ z^{-\frac{iam}{r_+-r_-}}(1 + z)^{-\frac{1}{2} - \frac{iam}{r_+-r_-}}C_{2}\mathbf{F}(\mathbf{a}-\mathbf{c}+1,\mathbf{b}-\mathbf{c}+1;2-\mathbf{c};-z).
\end{align}
The solution is valid throughout the entire spacetime except for the region inside the event horizon, which is beyond the consideration. Since the TLNs are determined by the boundary conditions, we can use the analytic solution to catch the values at both event horizon and spatial infinity. However, in Sec.(\ref{section:Love number calculation}) we will see that we can obtain the boundary values more convinient by the connection formula.

\section{EXTRACTING THE TLNS}\label{section:Love number calculation}

The TLNs in astrophysics describe the deformability of a celestial body immersed in an external tidal field. In GR or beyond GR, the concept of the TLNs can be generalized to the static (linear) response of a test field to an external field, which describes the profile from the perturbation equation satisfied by the test field. The general formalism of the perturbation equations can be written as \cite{Chakraborty:2026qru,rodriguez2026love}:
\begin{align}
    \hat{L} \phi(r)=0,
\end{align}
with $\hat{L}$ the operator describing the perturbations. In GR the equation corresponds to the Regge-Wheeler equation for the axial part in Schwarzschild spacetime or the radial Teukolsky equation in Kerr spacetime, for generic spin weight, respectively. The asymptotic behavior of the solution at spatial infinity has the general form \cite{rodriguez2026love}:
\begin{align}
    \phi(\tilde{r}) \sim \tilde{r}^{\ell-s}(1+\kappa \tilde{r}^{-2\ell-1})[1 + \mathcal{O}(\tilde{r}^{-1})],
\end{align}
where we have introduced a dimensionless variable $\tilde{r}$. The solution contains a growing mode, which can be regarded as the external tidal field, and a decaying mode, which is understood as the induced response. The ratio of the coefficient of the decaying mode and the growing mode, $\kappa$, is defined as the dimensionless tidal Love number. However, we should point out that the real part of $\kappa$ defines the conservative response, and its imaginary part encodes the dissipative response, yielding the dissipation numbers \cite{Goldberger2006}. In GR, the bosons ($s=0,1,2$) have vanishing TLNs and fermions ($s=1/2$) have non-vanishing TLNs, except for the extremal RN black holes that the fermionic TLNs identically vanish.

It can be easily checked that near the horizon the variable $z\to 0$, the radial function behaves as
\begin{align}
    R(z)\sim C_1 z^{-\frac{1}{2} + \frac{iam}{r_+-r_-}} + C_2 z^{-\frac{iam}{r_+-r_-}},
\end{align}
and the ingoing wave condition requires $C_2 = 0$. Note that the regularity can also be directly
inferred by imposing regularity of the static solution in the ingoing Eddington coordinates and requiring the radial function to be regular \cite{LeTiec:2020bos,paniKerr}.

The full solution is then obtained by analytically continuing this branch to $z\to +\infty$, i.e., $r\to +\infty$, where it becomes a linear combination of the two independent asymptotic behaviors by the connection formula of hypergeometric fucntion:
\begin{align}
    \mathbf{F}(\mathbf{a},\mathbf{b};\mathbf{c};-z) &= \frac{\Gamma(c)\Gamma(b - a)(-z)^{-a} }{\Gamma(b)\Gamma(c - a)} \mathbf{F}(a, 1 - c + a; 1 - b + a; -1/z)\nonumber\\
    &+ \frac{\Gamma(c)\Gamma(a - b)(-z)^{-b}}{\Gamma(a)\Gamma(c - b)} \mathbf{F}(b, 1 - c + b; 1 - a + b; -1/z).
\end{align}
At the large-$r$ limit we can simplify the behaviour as $z+1\to z$, or equivently $r-r_+\to r$, the expansion in the limit $z\to +\infty$ gives
\begin{align}
    R(r)&\sim \frac{(r_+ - r_-)^{l+\frac{3}{2}} r^{-\frac{3}{2} - l} C_1 \Gamma(-1 - 2l) \Gamma\left(\frac{1}{2} + \frac{2iam}{r_+ - r_-}\right)}{\Gamma\left(-\frac{1}{2} - l\right) \Gamma\left(-l + \frac{2iam}{r_+ - r_-}\right)} \\
    &+ \frac{(r_+ - r_-)^{-l+\frac{1}{2}} r^{-\frac{1}{2} + l} C_1 \Gamma(1 + 2l) \Gamma\left(\frac{1}{2} + \frac{2iam}{r_+ - r_-}\right)}{\Gamma\left(\frac{1}{2} + l\right) \Gamma\left(1 + l + \frac{2iam}{r_+ - r_-}\right)}.
\end{align}
By virtue of the definition of TLNs, we can read off directly from the above
\begin{align}\label{eq:Love number}
    \kappa = \frac{(\frac{r_+ - r_-}{r_+})^{2l+1} \Gamma(-1 - 2l) \Gamma\left(\frac{1}{2} + l\right) \Gamma\left(1 + l + \frac{2iam}{r_+ - r_-}\right)}{\Gamma\left(-\frac{1}{2} - l\right) \Gamma(1 + 2l) \Gamma\left(-l + \frac{2iam}{r_+ - r_-}\right)},
\end{align}
where we have rescaled the variable as $r/r_+$ for the decaying mode so as to be dimensionless in the extraction of the TLNs.

Note that we can analytically continue $l \in \mathbb{C}$ for the expansion to be well-defined \cite{Chia:2020yla,LeTiec:2020bos,Kol:2012}. For a general complex values, Eq.(\ref{eq:Love number}) can be simplified with the help of useful relations between the Gamma functions:
\begin{align}
    \Gamma(x)\Gamma(1 - x) = \frac{\pi}{\sin \pi x},
\end{align}
\begin{align}
    \Gamma(x+1) = x\Gamma(x),
\end{align}
and the following relations for complex arguments that will be useful for the fermionic (half-integer spin) TLNs
\begin{align}
    \left|\Gamma\left(\frac{1}{2} + n + bi\right)\right|^2 = \frac{\pi}{\cosh(\pi b)} \prod_{k=1}^{n} \left[\left(k - \frac{1}{2}\right)^2 + b^2\right],
\end{align}
with real quantity $b$.

In order to obtain the physical multipole moments, we need to analytically continue back the response to integer or half-integer values of $l$. After the simplifications the form of the TLNs can be translated, for half-integer representing the fermionic responses, into
\begin{align}
    \kappa &= \frac{(\frac{r_+ - r_-}{r_+})^{2l+1} \left(l-\frac{1}{2}\right)!  \left( l+\frac{1}{2}\right)! }{(2l+1)! (2l)!}\prod_{k=1}^{l+\frac{1}{2}} \left[\left(k-\frac{1}{2}\right)^2 + \left(\frac{2am}{r_+ - r_-}\right)^2\right]\\
    &= \frac{ \left(l-\frac{1}{2}\right)!  \left( l+\frac{1}{2}\right)! }{(2l+1)! (2l)!}\prod_{k=1}^{l+\frac{1}{2}} \left[\left(k-\frac{1}{2}\right)^2(1 - \frac{r_-}{r_+})^2 + \left(\frac{2am}{r_+}\right)^2\right].
\end{align}
This formula can be directly applied to the spin weight $-1/2$ part by exchanging $1/2\to-1/2$. It can be seen that the formula has the similar form of that in the Kerr case, with the charge contribute to the function $\Delta=r^2 - 2Mr + a^2 + Q^2$ as well as to $r_+-r_-$. Remarkably, the fermionic response function is real and nonvanishing for both Kerr and KN black holes, totally contrary to the bosonic response that are purely imaginary \cite{paniKerr}. It should be noted that the fermionic responses are directly tied to physical observables, since the wave functions from which they are derived are associated with the probabilities of spin-up and spin-down particles.

For the extremal KN black holes, in which case the outer and inner horizons degenerate
\begin{align}
    r_+ - r_-\to0,
\end{align}
the fermionic TLNs then reaches
\begin{align}
    \kappa\to \frac{ \left(l-\frac{1}{2}\right)!  \left( l+\frac{1}{2}\right)! }{(2l+1)! (2l)!}\left(\frac{2am}{r_+}\right)^{2l+1},
\end{align}
which is generally nonzero. This extremal behavior of fermionic TLNs demonstrates the different results in the extremal RN case. In fact, it is believed that static fermionic TLNs of  asymptotically flat black hole vanish identically in the extremal case even in the theories beyond GR \cite{pang2026extremal}. Since the KN metric can be regarded as the sufficiently general solution of an asymptotically flat black hole spacetime, the non-spinning limit $a\to 0$ reproduces the RN metric, as well as the fermionic TLNs
\begin{align}
    \kappa \to 0,
\end{align}
reproduce the values of the extremal RN case. Note that the degeneration of the two horizons is controlled by two parameters $a$ and $Q$ for KN black hole, we can formally regard the charge $Q$ as a parameterized modification to the angular momentum, i.e., the angular momentum can be rewritten as $a^2(Q)=a^2 + Q^2$. It should be emphasized that the nonzero value of angular parameter $a(Q)$ deforms the spacetime from the spherical symmetry to the axisymmetric symmetry due to the angular momentum $a$, not the charge $Q$, which is revealed by the nonvanishing of the fermionnic TLNs in the extremal case for the charged spinning black holes as well as for the neutral spinning Kerr black holes.

It can be concluded that:
\begin{enumerate}
    \item For the extremal KN and Kerr black holes with $a^2(Q)=M^2$, the fermionic TLNs are nonvanishing, contrary to the spherically extremal black holes in GR.
    \item For general charged spinning black hole with $0<a^2(Q)<M^2$, the fermionic TLN for spin weight $1/2$ and $-1/2$ fields has a similar form of that in the neutral spinning Kerr spacetimes and is totally real.
    \item When the angular momentum is zero, the non-spinning results can be reproduced by the formula and give a vanishing fermionic TLNs in the extremal case.
\end{enumerate}
This highlights a qualitative distinction between the spherical and axisymmetric spacetimes, suggesting that the vanishing bosonic TLNs for the extremal charged non-spinning black holes does not straightforwardly extend to the spinning ones.

\section{CONClUSIONS AND DISCUSSIONS}\label{section:conclusion}
In this paper, we have investigated the fermionic tidal Love numbers of charged
spinning black holes of astrophysical interest, by solving the static massless
Dirac equation on a fixed KN background. The primary motivation of this work is to
clarify how angular momentum and electric charge affect the static fermionic tidal
response, and to understand the difference between spherical and axisymmetric black
hole spacetimes in the extremal limit.

Our calculation is based on the Newman--Penrose (NP) formalism. We decomposed the
massless Dirac equation into two independent chiral parts, introduced the null
tetrad adapted to the KN geometry, and translated the Weyl equations into
first-order equations for the dyad components of the spinor. Using spin-weighted
spheroidal harmonics, we separated the equations into radial and angular parts.
Imposing regularity at the outer horizon---equivalently, the ingoing-wave
condition---fixes one of the two independent solutions. From the asymptotic
expansion we read off the ratio between the decaying and growing modes, which defines
the fermionic TLN. The resulting fermionic TLNs are purely real. This is a
distinctive feature of the fermionic response, and stands in sharp contrast with the
bosonic case, where the static TLNs are purely imaginary
\cite{paniKerr,LeTiec:2020bos}. Moreover, the fermionic TLNs are generically
nonvanishing for both Kerr and KN black holes. In the general non-extremal case with
$a^2+Q^2<M^2$, the TLN depends on both the angular momentum $a$ and the electric
charge $Q$, but the charge enters the final expression only through the horizon
separation $r_+-r_-$ and the function $\Delta(r)=r^2-2Mr+a^2+Q^2$.

The most important result of this work concerns the extremal limit. For the extremal
KN black hole the two horizons degenerate, $r_+-r_-\to 0$, and the fermionic TLN
reduces to a finite expression proportional to $(2am/r_+)^{2l+1}$. Therefore the
fermionic TLN does not vanish in the extremal KN case as long as $a\neq 0$. This
behavior differs qualitatively from the extremal RN case, where the fermionic TLN
vanishes identically \cite{PANG2026140555}. It is not the charge but the angular
momentum that deforms the spacetime from spherical symmetry to axisymmetry, so that
the neutral spinning extremal Kerr limit also gives a nonvanishing result. The fact
that the fermionic response is real and nonvanishing for Kerr and KN black holes,
while the bosonic response vanishes, indicates that different spin sectors encode
different structural information about the background.

There are several directions for future work. First, our analysis is restricted to
the static linear response of a massless test Dirac field on a fixed KN background.
It would be interesting to include backreaction, nonlinear tidal effects, and massive
fermionic fields, since a massive Dirac spinor mixes the left and right chiral
components \cite{LEE1977}. Second, the present calculation focuses on the static
limit; a natural extension is to study the dynamical fermionic tidal response and
its dissipative part. It would also be valuable to extend the same NP and
hypergeometric matching method to modified gravity theories, especially to covariant
loop quantum black hole solutions, where the bosonic TLNs are known to be generally
nonzero and to exhibit logarithmic running \cite{13lp-hydg}. Since the vanishing of
fermionic TLNs occurs in the electrovacuum case for classical RN black holes,
charged and neutral covariant loop quantum black holes
\cite{zhangconPhysRevD.111.L081504,1tyh-87sr,shi2026lqginspiredblackholesolutions} provide a
useful testing ground for quantum-gravity effects in the fermionic sector. Moreover,
a systematic comparison between bosonic and fermionic TLNs for rotating and charged
black holes may help to identify the symmetries and selection rules that govern
black hole tidal response in GR and beyond.

\section*{ACKNOWlEDGEMENTS}
 This work is supported by the National Natural Science Foundation of China (NSFC) with Grant No.12275087.

\appendix
\section{Drief review of the NP formalism}\label{appendix}
In this appendix we will provide a brief review of the NP formalism which we have used in the derivation of equations. We just introduce the useful formula and quantities, more details can be found in Ref.\cite{newman_penrose,Teukolsky1973}.

Define a set of tetrads
\begin{align}
    (e_\mu)^a=\{(e_0)^a,(e_1)^a,(e_2)^a,(e_3)^a\},
\end{align}
where Latin letters denote abstract indices of any tensor, the Ricci rotation coefficients can be defined as
\begin{align}
    \omega_{\mu \nu \rho} = (e_\mu)^a (e_\nu)_{a;b} (e_\rho)^b.
\end{align}
In terms of the null tetrads
\begin{align}
    (\varepsilon_\mu)^a = \{ l^a, n^a, m^a, \bar{m}^a \}, \qquad \mu = 1, 2, 3, 4,
\end{align}
with constraints
\begin{align}
    -g_{ab} l^a n^b =g_{ab} m^a \bar{m}^b=1, \quad \mathrm{others} \quad g_{ab} (\varepsilon_\mu)^a (\varepsilon_\mu)^b=0.
\end{align}

In terms of null tetrads, the Ricci ratation coefficients are denoted as spin coefficients such that
\begin{align}
    \omega_{\mu \nu \rho} = (\varepsilon_\mu)^a (\varepsilon_\nu)_{a;b} (\varepsilon_\rho)^b.
\end{align}
The spin coefficients are defined as the directional derivatives of the null tetrads
\begin{align}
\kappa &= \omega_{311}, \\
\rho &= \omega_{314}, \\
\sigma &= \omega_{313}, \\
\tau &= \omega_{312}, \\
\nu &= -\omega_{422}, \\
\mu &= -\omega_{423}, \\
\lambda &= -\omega_{424}, \\
\pi &= -\omega_{421},
\end{align}
and
\begin{align}
\varepsilon &= \frac{1}{2}(\omega_{211} - \omega_{431}), \\
\gamma &= \frac{1}{2}(\omega_{212} - \omega_{432}), \\
\alpha &= \frac{1}{2}(\omega_{214} - \omega_{434}), \\
\beta &= \frac{1}{2}(\omega_{213} - \omega_{433}),
\end{align}
together with their complex conjugate.

Defining the directional derivatives
\begin{align}
    D=l^\mu \nabla_\mu, \quad \mathbf{\Delta}=n^\mu \nabla_\mu, \quad \delta=m^\mu \nabla_\mu, \quad \bar \delta=\bar{m}^\mu \nabla_\mu,
\end{align}
we have a commutation relation
\begin{align}
    [D - (p + 1)\epsilon + \bar{\epsilon} + q\rho - \bar{\rho}](\delta - p\beta + q\tau) - [\delta - (p + 1)\beta - \bar{\alpha} + \bar{\pi} + q\tau](D - p\epsilon + q\rho) = 0,
\end{align}
where $p$ and $q$ are any two constants.

\bibliography{reference} 

@article{gw170817,
  title = {GW170817: Measurements of Neutron Star Radii and Equation of State},
  author = {Abbott, B. P. and others},
  collaboration = {The LIGO Scientific Collaboration and the Virgo Collaboration},
  journal = {Phys. Rev. Lett.},
  volume = {121},
  issue = {16},
  pages = {161101},
  numpages = {16},
  year = {2018},
  month = {Oct},
  publisher = {American Physical Society},
  doi = {10.1103/PhysRevLett.121.161101},
  url = {https://link.aps.org/doi/10.1103/PhysRevLett.121.161101}
}

@article{newman_penrose,
    author = {Newman, Ezra and Penrose, Roger},
    title = {An Approach to Gravitational Radiation by a Method of Spin Coefficients},
    journal = {Journal of Mathematical Physics},
    volume = {3},
    number = {3},
    pages = {566-578},
    year = {1962},
    month = {05},
    issn = {0022-2488},
    doi = {10.1063/1.1724257},
    url = {https://doi.org/10.1063/1.1724257}
}

@article{Teukolsky1973,
  title = {Perturbations of a Rotating Black Hole. I. Fundamental Equations for Gravitational, Electromagnetic, and Neutrino-Field Perturbations},
  author = {Teukolsky, Saul A.},
  journal = {The Astrophysical Journal},
  volume = {185},
  number = {2},
  pages = {635--648},
  year = {1973},
  month = {October},
  publisher = {American Astronomical Society},
  doi = {10.1086/152444},
  url = {https://doi.org/10.1086/152444},
  issn = {0004-637X},
  bibcode = {1973ApJ...185..635T}
}

@article{Love:1909yed,
  author  = {Love, A. E. H.},
  title   = {The yielding of the earth to disturbing forces},
  journal = {Proc. R. Soc. Lond. A},
  volume  = {82},
  pages   = {73},
  year    = {1909},
  doi     = {10.1098/rspa.1909.0008}
}

@article{Binnington:2009bb,
  author        = {Binnington, T. and Poisson, E.},
  title         = {Relativistic theory of tidal {Love} numbers},
  journal       = {Phys. Rev. D},
  volume        = {80},
  pages         = {084018},
  year          = {2009},
  doi           = {10.1103/PhysRevD.80.084018},
  eprint        = {0906.1366},
  archivePrefix = {arXiv}
}

@article{Damour:2009vw,
  title = {Relativistic tidal properties of neutron stars},
  author = {Damour, Thibault and Nagar, Alessandro},
  journal = {Phys. Rev. D},
  volume = {80},
  issue = {8},
  pages = {084035},
  numpages = {21},
  year = {2009},
  month = {Oct},
  publisher = {American Physical Society},
  doi = {10.1103/PhysRevD.80.084035},
  url = {https://doi.org/10.1103/PhysRevD.80.084035}
}

@misc{rodriguez2026love,
      title={Love numbers of black holes and compact objects}, 
      author={María J. Rodríguez and Luca Santoni and Adam R. Solomon},
      year={2026},
      eprint={2604.08653},
      archivePrefix={arXiv},
      primaryClass={gr-qc},
      url={https://arxiv.org/abs/2604.08653}
}

@misc{Chakraborty:2026qru,
  author        = {Chakraborty, S. and Pani, P.},
  title         = {{Tidal Response of Compact Objects}},
  year          = {2026},
  eprint        = {2604.08679},
  archivePrefix = {arXiv},
  url           = {https://arxiv.org/abs/2604.08679}
}

@article{Hinderer2008,
  title = {Tidal Love numbers of neutron stars},
  author = {Hinderer, Tanja},
  journal = {The Astrophysical Journal},
  volume = {677},
  number = {2},
  pages = {1216--1220},
  year = {2008},
  month = {apr},
  publisher = {American Astronomical Society},
  doi = {10.1086/533487},
  url = {https://doi.org/10.1086/533487}
}

@article{Flanagan2008,
  title = {Constraining neutron star tidal Love numbers with gravitational wave detectors},
  author = {Flanagan, Eanna E. and Hinderer, Tanja},
  journal = {Physical Review D},
  volume = {77},
  number = {2},
  pages = {021502},
  year = {2008},
  month = {jan},
  publisher = {American Physical Society},
  doi = {10.1103/PhysRevD.77.021502},
  url = {https://doi.org/10.1103/PhysRevD.77.021502}
}

@article{Damour2012,
  title = {Measurability of the tidal polarizability of neutron stars in late-inspiral gravitational-wave signals},
  author = {Damour, Thibault and Nagar, Alessandro and Villain, Lo{\"i}c},
  journal = {Physical Review D},
  volume = {85},
  number = {12},
  pages = {123007},
  year = {2012},
  month = {jun},
  publisher = {American Physical Society},
  doi = {10.1103/PhysRevD.85.123007},
  url = {https://doi.org/10.1103/PhysRevD.85.123007}
}

@article{Yagi2013,
  title = {I-Love-Q},
  author = {Yagi, Kent and Yunes, Nicol{\'a}s},
  journal = {Science},
  volume = {341},
  number = {6144},
  pages = {365--368},
  year = {2013},
  month = {jul},
  publisher = {American Association for the Advancement of Science},
  doi = {10.1126/science.1236462},
  url = {https://doi.org/10.1126/science.1236462}
}

@article{Yagi2016,
  title = {I-Love-Q Relations: From Compact Stars to Black Holes},
  author = {Yagi, Kent and Yunes, Nicol{\'a}s},
  journal = {Classical and Quantum Gravity},
  volume = {33},
  number = {9},
  pages = {095005},
  year = {2016},
  month = {may},
  publisher = {IOP Publishing},
  doi = {10.1088/0264-9381/33/9/095005},
  url = {https://doi.org/10.1088/0264-9381/33/9/095005}
}

@article{Gurlebeck:2015xpa,
  author        = {G{\"u}rlebeck, N.},
  title         = {No-hair theorem for {Black Holes} in {Astrophysical Environments}},
  journal       = {Phys. Rev. Lett.},
  volume        = {114},
  pages         = {151102},
  year          = {2015},
  doi           = {10.1103/PhysRevLett.114.151102},
  eprint        = {1503.03240},
  archivePrefix = {arXiv}
}

@article{Poisson:2014gka,
  author        = {Poisson, E.},
  title         = {Tidal deformation of a slowly rotating black hole},
  journal       = {Phys. Rev. D},
  volume        = {91},
  pages         = {044004},
  year          = {2015},
  doi           = {10.1103/PhysRevD.91.044004},
  eprint        = {1411.4711},
  archivePrefix = {arXiv}
}

@article{Chia:2020yla,
  author        = {Chia, H. S.},
  title         = {Tidal {Deformation} and {Dissipation} of {Rotating Black Holes}},
  journal       = {Phys. Rev. D},
  volume        = {104},
  pages         = {024013},
  year          = {2021},
  doi           = {10.1103/PhysRevD.104.024013},
  eprint        = {2010.07300},
  archivePrefix = {arXiv}
}

@article{Landry:2015zfa,
  author        = {Landry, P. and Poisson, E.},
  title         = {Tidal deformation of a slowly rotating material body. {External} metric},
  journal       = {Phys. Rev. D},
  volume        = {91},
  pages         = {104018},
  year          = {2015},
  doi           = {10.1103/PhysRevD.91.104018},
  eprint        = {1503.07366},
  archivePrefix = {arXiv}
}

@article{Pani:2015hfa,
  author        = {Pani, P. and Gualtieri, L. and Maselli, A. and Ferrari, V.},
  title         = {Tidal deformations of a spinning compact object},
  journal       = {Phys. Rev. D},
  volume        = {92},
  pages         = {024010},
  year          = {2015},
  doi           = {10.1103/PhysRevD.92.024010},
  eprint        = {1503.07365},
  archivePrefix = {arXiv}
}

@article{LeTiec:2020bos,
  author        = {Le Tiec, A. and Casals, M. and Franzin, E.},
  title         = {Tidal {Love Numbers} of {Kerr Black Holes}},
  journal       = {Phys. Rev. D},
  volume        = {103},
  pages         = {084021},
  year          = {2021},
  doi           = {10.1103/PhysRevD.103.084021},
  eprint        = {2010.15795},
  archivePrefix = {arXiv}
}

@article{Hui_2022,
doi = {10.1088/1475-7516/2022/01/032},
url = {https://doi.org/10.1088/1475-7516/2022/01/032},
year = {2022},
month = {jan},
publisher = {IOP Publishing},
volume = {2022},
number = {01},
pages = {032},
author = {Hui, Lam and Joyce, Austin and Penco, Riccardo and Santoni, Luca and Solomon, Adam R.},
title = {Ladder symmetries of black holes. Implications for love numbers and no-hair theorems},
journal = {Journal of Cosmology and Astroparticle Physics},
}

@article{PhysRevD.5.2403,
  title = {Nonexistence of Baryon Number for Black Holes. II},
  author = {Bekenstein, Jacob D.},
  journal = {Phys. Rev. D},
  volume = {5},
  issue = {10},
  pages = {2403--2412},
  numpages = {0},
  year = {1972},
  month = {May},
  publisher = {American Physical Society},
  doi = {10.1103/PhysRevD.5.2403},
  url = {https://link.aps.org/doi/10.1103/PhysRevD.5.2403}
}

@article{paniKerr,
  title = {Fermionic response of black holes in general relativity},
  author = {Chakraborty, Sumanta and Heidmann, Pierre and Pani, Paolo},
  journal = {Phys. Rev. D},
  volume = {113},
  issue = {6},
  pages = {L061503},
  numpages = {8},
  year = {2026},
  month = {Mar},
  publisher = {American Physical Society},
  doi = {10.1103/2yr1-9ymw},
  url = {https://link.aps.org/doi/10.1103/2yr1-9ymw}
}

@misc{panikn,
      title={Vanishing Love Numbers of Kerr-Newman Black Holes}, 
      author={Sumanta Chakraborty and Takuya Katagiri and Paolo Pani and Jun-Xi Shi},
      year={2026},
      eprint={2610.17179},
      archivePrefix={arXiv},
      primaryClass={gr-qc},
      url={https://arxiv.org/abs/2610.17179}, 
}

@article{PANG2026140555,
title = {Fermionic Love number of Reissner-Nordström black holes},
journal = {Physics Letters B},
volume = {878},
pages = {140555},
year = {2026},
issn = {0370-2693},
doi = {https://doi.org/10.1016/j.physletb.2026.140555},
url = {https://www.sciencedirect.com/science/article/pii/S0370269326004089},
author = {Xiankai Pang and Yu Tian and Hongbao Zhang and Qingquan Jiang}
}

@misc{pang2026extremal,
      title={Extremal non-rotating black holes have no fermionic Love}, 
      author={Xiankai Pang and Yu Tian and Hongbao Zhang},
      year={2026},
      eprint={2608.15479},
      archivePrefix={arXiv},
      primaryClass={gr-qc},
      url={https://arxiv.org/abs/2608.15479}, 
}

@article{Hui:2021vcv,
doi = {10.1088/1475-7516/2022/01/032},
url = {https://doi.org/10.1088/1475-7516/2022/01/032},
year = {2022},
month = {jan},
publisher = {IOP Publishing},
volume = {2022},
number = {01},
pages = {032},
author = {Hui, Lam and Joyce, Austin and Penco, Riccardo and Santoni, Luca and Solomon, Adam R.},
title = {Ladder symmetries of black holes. Implications for love numbers and no-hair theorems},
journal = {Journal of Cosmology and Astroparticle Physics}
}

@article{Hui:2022vbh,
   title={Near-zone symmetries of Kerr black holes},
   volume={2022},
   ISSN={1029-8479},
   url={http://dx.doi.org/10.1007/JHEP09(2022)049},
   DOI={10.1007/jhep09(2022)049},
   number={9},
   journal={Journal of High Energy Physics},
   publisher={Springer Science and Business Media LLC},
   author={Hui, Lam and Joyce, Austin and Penco, Riccardo and Santoni, Luca and Solomon, Adam R.},
   year={2022}}

@article{Charalambous:2021kcz,
  author        = {Charalambous, P. and Dubovsky, S. and Ivanov, M. M.},
  title         = {Hidden {Symmetry} of {Vanishing Love}},
  journal       = {Phys. Rev. Lett.},
  volume        = {127},
  pages         = {101101},
  year          = {2021},
  doi           = {10.1103/PhysRevLett.127.101101},
  eprint        = {2103.01234},
  archivePrefix = {arXiv}
}

@article{Berens_2023,
doi = {10.1088/1475-7516/2023/06/056},
url = {https://doi.org/10.1088/1475-7516/2023/06/056},
year = {2023},
month = {jun},
publisher = {IOP Publishing},
volume = {2023},
number = {06},
pages = {056},
author = {Berens, Roman and Hui, Lam and Sun, Zimo},
title = {Ladder symmetries of black holes and de Sitter space:  love numbers and quasinormal modes},
journal = {Journal of Cosmology and Astroparticle Physics}
}

@article{Zhouprl,
  title = {Vanishing of Black Hole Tidal Love Numbers from Scattering Amplitudes},
  author = {Ivanov, Mikhail M. and Zhou, Zihan},
  journal = {Phys. Rev. Lett.},
  volume = {130},
  issue = {9},
  pages = {091403},
  numpages = {6},
  year = {2023},
  month = {Mar},
  publisher = {American Physical Society},
  doi = {10.1103/PhysRevLett.130.091403},
  url = {https://link.aps.org/doi/10.1103/PhysRevLett.130.091403}
}

@misc{kerrnewmanmetricreview,
      title={The Kerr-Newman metric: A Review}, 
      author={Tim Adamo and E. T. Newman},
      year={2016},
      eprint={1410.6626},
      archivePrefix={arXiv},
      primaryClass={gr-qc},
      url={https://arxiv.org/abs/1410.6626}, 
}

@article{kerrnewmanfirst,
    author = {Newman, E. T. and Couch, E. and Chinnapared, K. and Exton, A. and Prakash, A. and Torrence, R.},
    title = {Metric of a Rotating, Charged Mass},
    journal = {Journal of Mathematical Physics},
    volume = {6},
    number = {6},
    pages = {918-919},
    year = {1965},
    month = {06},
    issn = {0022-2488},
    doi = {10.1063/1.1704351},
    url = {https://doi.org/10.1063/1.1704351},
}

@article{kerr1,
    author = {Debney, G. C. and Kerr, R. P. and Schild, A.},
    title = {Solutions of the Einstein and Einstein‐Maxwell Equations},
    journal = {Journal of Mathematical Physics},
    volume = {10},
    number = {10},
    pages = {1842-1854},
    year = {1969},
    month = {10},
    issn = {0022-2488},
    doi = {10.1063/1.1664769},
    url = {https://doi.org/10.1063/1.1664769},
}

@article{kerr2,
doi = {10.1088/0305-4470/15/10/021},
url = {https://doi.org/10.1088/0305-4470/15/10/021},
year = {1982},
month = {oct},
publisher = {},
volume = {15},
number = {10},
pages = {3173},
author = {P O Mazur},
title = {Proof of uniqueness of the Kerr-Newman black hole solution},
journal = {Journal of Physics A: Mathematical and General}
}

@article{kerr3,
title = {New coordinates for Kerr–Newman black hole radiation},
journal = {Physics Letters B},
volume = {618},
number = {1},
pages = {14-22},
year = {2005},
issn = {0370-2693},
doi = {https://doi.org/10.1016/j.physletb.2005.05.024},
url = {https://www.sciencedirect.com/science/article/pii/S0370269305006441},
author = {Jingyi Zhang and Zheng Zhao}
}

@article{kerr4,
  title = {Quasinormal modes of weakly charged Kerr-Newman spacetimes},
  author = {Mark, Zachary and Yang, Huan and Zimmerman, Aaron and Chen, Yanbei},
  journal = {Phys. Rev. D},
  volume = {91},
  issue = {4},
  pages = {044025},
  numpages = {8},
  year = {2015},
  month = {Feb},
  publisher = {American Physical Society},
  doi = {10.1103/PhysRevD.91.044025},
  url = {https://link.aps.org/doi/10.1103/PhysRevD.91.044025}
}

@article{kerr5,
    author = {Nathanail, Antonios and Most, Elias R. and Rezzolla, Luciano},
    title = {Gravitational collapse to a Kerr–Newman black hole},
    journal = {Monthly Notices of the Royal Astronomical Society: Letters},
    volume = {469},
    number = {1},
    pages = {L31-L35},
    year = {2017},
    month = {07},
    issn = {1745-3925},
    doi = {10.1093/mnrasl/slx035},
    url = {https://doi.org/10.1093/mnrasl/slx035},
}

@article{kerr6,
  title = {Black hole shadow in an asymptotically flat, stationary, and axisymmetric spacetime: The Kerr-Newman and rotating regular black holes},
  author = {Tsukamoto, Naoki},
  journal = {Phys. Rev. D},
  volume = {97},
  issue = {6},
  pages = {064021},
  numpages = {12},
  year = {2018},
  month = {Mar},
  publisher = {American Physical Society},
  doi = {10.1103/PhysRevD.97.064021},
  url = {https://link.aps.org/doi/10.1103/PhysRevD.97.064021}
}

@article{Dudley1979,
  title = {Covariant perturbed wave equations in arbitrary type-D backgrounds},
  author = {Dudley, Alan L. and Finley, J. D.},
  journal = {Journal of Mathematical Physics},
  volume = {20},
  number = {2},
  pages = {311--328},
  year = {1979},
  month = {Feb},
  publisher = {American Institute of Physics},
  doi = {10.1063/1.524064},
  url = {https://doi.org/10.1063/1.524064},
  issn = {0022-2488}
}

@article{knseparation1,
  title = {Quasinormal modes of Kerr-Newman black holes: Coupling of electromagnetic and gravitational perturbations},
  author = {Berti, Emanuele and Kokkotas, Kostas D.},
  journal = {Phys. Rev. D},
  volume = {71},
  issue = {12},
  pages = {124008},
  numpages = {11},
  year = {2005},
  month = {Jun},
  publisher = {American Physical Society},
  doi = {10.1103/PhysRevD.71.124008},
  url = {https://link.aps.org/doi/10.1103/PhysRevD.71.124008}
}

@article{Dias:2022,
  author  = {Dias, {\'O}scar J. C. and Godazgar, Mahdi and Santos, Jorge E.},
  title   = {Eigenvalue repulsions and quasinormal mode spectra of {Kerr-Newman}: an extended study},
  journal = {Journal of High Energy Physics},
  volume  = {2022},
  number  = {7},
  pages   = {76},
  year    = {2022},
  month   = {jul},
  doi     = {10.1007/JHEP07(2022)076},
  url     = {https://doi.org/10.1007/JHEP07(2022)076},
  issn    = {1029-8479},
}

@article{Ferrari1984,
    author = {Bellezza, V. and Ferrari, V.},
    title = {Coupled electromagnetic and gravitational linearized perturbations of the Kerr–Newman metric},
    journal = {Journal of Mathematical Physics},
    volume = {25},
    number = {6},
    pages = {1985-1990},
    year = {1984},
    month = {06},
    issn = {0022-2488},
    doi = {10.1063/1.526391},
    url = {https://doi.org/10.1063/1.526391},
}

@article{Giorgi2022,
author = {Giorgi, Elena},
title = {Electromagnetic-gravitational perturbations of Kerr–Newman spacetime: The Teukolsky and Regge–Wheeler equations},
journal = {Journal of Hyperbolic Differential Equations},
volume = {19},
number = {01},
pages = {1-139},
year = {2022},
doi = {10.1142/S0219891622500011},
URL = {https://doi.org/10.1142/S0219891622500011},
eprint = {https://doi.org/10.1142/S0219891622500011},
}

@article{zhangconPhysRevD.111.L081504,
  title = {Black holes and covariance in effective quantum gravity},
  author = {Zhang, Cong and Lewandowski, Jerzy and Ma, Yongge and Yang, Jinsong},
  journal = {Phys. Rev. D},
  volume = {111},
  issue = {8},
  pages = {L081504},
  numpages = {7},
  year = {2025},
  month = {Apr},
  publisher = {American Physical Society},
  doi = {10.1103/PhysRevD.111.L081504},
  url = {https://link.aps.org/doi/10.1103/PhysRevD.111.L081504}
}

@article{1tyh-87sr,
  title = {Black holes in effective loop quantum gravity: Covariant holonomy modifications},
  author = {Belfaqih, Idrus Husin and Bojowald, Martin and Brahma, Suddhasattwa and Duque, Erick I.},
  journal = {Phys. Rev. D},
  volume = {112},
  issue = {4},
  pages = {046022},
  numpages = {54},
  year = {2025},
  month = {Aug},
  publisher = {American Physical Society},
  doi = {10.1103/1tyh-87sr},
  url = {https://link.aps.org/doi/10.1103/1tyh-87sr}
}

@article{13lp-hydg,
  title = {Love numbers of covariant loop quantum black holes},
  author = {Motaharfar, Meysam and Singh, Parampreet},
  journal = {Phys. Rev. D},
  volume = {112},
  issue = {6},
  pages = {066008},
  numpages = {26},
  year = {2025},
  month = {Sep},
  publisher = {American Physical Society},
  doi = {10.1103/13lp-hydg},
  url = {https://link.aps.org/doi/10.1103/13lp-hydg}
}

@article{Goldberger2006,
  title = {An Effective Field Theory of Gravity for Extended Objects},
  author = {Goldberger, Walter D. and Rothstein, Ira Z.},
  journal = {Physical Review D},
  volume = {73},
  issue = {10},
  pages = {104029},
  year = {2006},
  month = {May},
  publisher = {American Physical Society},
  doi = {10.1103/PhysRevD.73.104029},
  url = {https://doi.org/10.1103/PhysRevD.73.104029}
}

@article{Porto2016,
  title = {The effective field theorist’s approach to gravitational dynamics},
  author = {Porto, Rafael A.},
  journal = {Physics Reports},
  volume = {633},
  pages = {1--104},
  year = {2016},
  month = {May},
  publisher = {Elsevier},
  doi = {10.1016/j.physrep.2016.04.003},
  url = {https://doi.org/10.1016/j.physrep.2016.04.003},
  issn = {0370-1573}
}

@article{Cardoso2018,
  title = {Black Holes in an Effective Field Theory Extension of General Relativity},
  author = {Cardoso, Vitor and Kimura, Masashi and Maselli, Andrea and Senatore, Leonardo},
  journal = {Physical Review Letters},
  volume = {121},
  issue = {25},
  pages = {251105},
  year = {2018},
  month = {Dec},
  publisher = {American Physical Society},
  doi = {10.1103/PhysRevLett.121.251105},
  url = {https://doi.org/10.1103/PhysRevLett.121.251105}
}

@article{Kol:2012,
  author  = {Kol, Barak and Smolkin, Michael},
  title   = {Black hole stereotyping: induced gravito-static polarization},
  journal = {Journal of High Energy Physics},
  volume  = {2012},
  number  = {2},
  pages   = {10},
  year    = {2012},
  doi     = {10.1007/JHEP02(2012)010}
}

@article{Veitch2015,
  title = {Parameter estimation for compact binaries with ground-based gravitational-wave observations using the LALInference software library},
  author = {Veitch, J. and others},
  journal = {Phys. Rev. D},
  volume = {91},
  issue = {4},
  pages = {042003},
  numpages = {25},
  year = {2015},
  month = {Feb},
  publisher = {American Physical Society},
  doi = {10.1103/PhysRevD.91.042003},
  url = {https://link.aps.org/doi/10.1103/PhysRevD.91.042003}
}

@article{GEORGE2018,
title = {Deep Learning for real-time gravitational wave detection and parameter estimation: Results with Advanced LIGO data},
journal = {Physics Letters B},
volume = {778},
pages = {64-70},
year = {2018},
issn = {0370-2693},
doi = {https://doi.org/10.1016/j.physletb.2017.12.053},
url = {https://www.sciencedirect.com/science/article/pii/S0370269317310390},
author = {Daniel George and E.A. Huerta}
}

@misc{shenping2026,
      title={Hierarchical Parameter Estimation for Intrinsic Parameters of Extreme-mass-ratio Inspirals Using Deep Learning}, 
      author={Ping Shen and Wen-Biao Han and Minghui Du},
      year={2026},
      eprint={2610.19682},
      archivePrefix={arXiv},
      primaryClass={gr-qc},
      url={https://arxiv.org/abs/2610.19682}, 
}

@article{LEE1977,
title = {Massive spin-12 wave around a Kerr-Newman black hole},
journal = {Physics Letters B},
volume = {68},
number = {2},
pages = {152-156},
year = {1977},
issn = {0370-2693},
doi = {https://doi.org/10.1016/0370-2693(77)90189-7},
url = {https://www.sciencedirect.com/science/article/pii/0370269377901897},
author = {C.H. Lee}
}

@misc{shi2026lqginspiredblackholesolutions,
      title={LQG-inspired black hole solutions in (2+1)-dimensions}, 
      author={Zijian Shi and Xiangdong Zhang},
      year={2026},
      eprint={2609.23044},
      archivePrefix={arXiv},
      primaryClass={gr-qc},
      url={https://arxiv.org/abs/2609.23044}, 
}

@article{DuYongbin2026,
  title = {Bosonic and fermionic Love numbers of a static acoustic black hole},
  author = {Du, Yongbin and Zhang, Xiangdong},
  journal = {APS Open Sci.},
  volume = {1},
  pages = {000012},
  numpages = {13},
  year = {2026},
  month = {May},
  publisher = {American Physical Society},
  doi = {10.1103/35lw-pvfz},
  url = {https://link.aps.org/doi/10.1103/35lw-pvfz}
}

@misc{liu2025quasinormalmodestidallove,
      title={Quasinormal modes and tidal Love numbers of covariant effective quantum black holes with cosmological constant}, 
      author={Yunlong Liu and Xiangdong Zhang},
      year={2025},
      eprint={2509.12013},
      archivePrefix={arXiv},
      primaryClass={gr-qc},
      url={https://arxiv.org/abs/2509.12013}, 
}
\end{document}